# Motivated Emotional Mind: Selective Reactivation of Sensory Maps

Vladimir Veselov* & Wiesław L. Galus*

Author affiliations: * - independent researcher

Corresponding author: Wieslaw Galus [wieslaw25@gmail.com]

### Abstract

Within the Motivated Emotional Mind (MEM) model, we investigate a circuit inspired by the organisation of the visual cortex. It connects a lower-level sensory map, as in primary visual cortex, to a higher-level population that integrates object features. The feedforward pathway conveys sensory signals, and descending projections can reactivate a pattern corresponding to a learned feature. We derive a two-level feedback model with delay from the MEM equations and identify the threshold at which the resting state loses stability. In a spiking simulation incorporating local excitation and inhibition, we measure higher-level activity and the identity of the feature decoded from the lower-level map separately after cue offset. Across 384 trials in 16 networks, the mean firing rate of the higher-level population exceeded threshold in the 65–125 ms window in 90.4% of trials in the intact circuit and 90.1% after the targets of descending connections were swapped. After this swap, the opposite feature was decoded in 319 trials. Shifting the window 5 ms earlier yielded 322 decodes of the cue-consistent feature. After a coordinated swap in both pathways, the opposite feature and elevated higher-level activity were detected in the same 344 trials across all five windows. Cutting the descending pathway eliminated the detectable late response, while increasing the dispersion of feedback delays weakened selective reconstruction. These results suggest that accurately targeted and synchronised feedback may support perceptual continuity in biological brains by sustaining the representation of a feature that is briefly occluded or faintly visible. This prediction can be tested by comparing feature readouts in visual cortex with visibility judgements after selective attenuation of feedback.

## 1. The MEM model of the embodied mind and the scope of the study

The Motivated Emotional Mind (MEM) is a model of the embodied mind that describes how the brain functions within an organism that senses stimuli, acts on its environment and registers the consequences of its actions through its own receptors. Here we investigate one mechanism within this architecture. We track the activation of a learned pattern across two interacting levels of a network. Following stimulus offset, we examine whether activation decays or is sustained by feedback, and whether that feedback reconstructs a particular feature in the lower-level sensory map.

Both studies build on a mathematical model of an embodied cognitive system (Galus & Starzyk, 2026). *From Semblions to Language in the Motivated Emotional Mind Model*[1] examined the learning of sign–content associations, retention of a message interpretation and the uptake of a correction (Galus & Veselov, 2026, §16). Here we examine a local loop between two levels after sensory input ceases. We distinguish three events. The first is loss of stability of the reference state under small perturbations.

[1] This work is referred to below as G&V.

The second is the initiation of reverberation by a finite-amplitude input. The third is selective reconstruction of the target feature, measured after input offset. This distinction defines the scope of the two circuit models and of their subsequent comparison with the language map.

## 1.1. The modelled organism and the consequences of its actions

The biological model is an organism with a central nervous system, receptors and effectors. The external senses register changes in the environment. Proprioception conveys the body's position and movement, and interoception conveys its internal state, including signals associated with organ distension and cardiorespiratory activity. The brain combines this information with memory and current needs to select an action programme. Effectors such as muscles execute the action. The action changes the environment or the state of the body, and receptors register the resulting change. This information lets the organism assess the actual outcome and adjust its next movement (Galus & Starzyk, 2021, 2026, Sections 2, 4 and 8; Galus, 2024a, 2024b, 2027).

When an organism reaches for a cup, vision provides information about its location and the motor system guides the hand. Vision and proprioception track the movement, and touch signals whether the fingers have reached the handle. If the outcome differs from the expected one, the organism can adjust the hand trajectory or grip force. Sensory input generated by an organism's own actions is termed reafference (Crapse & Sommer, 2008). In MEM, this sensorimotor loop maintains appropriate internal regulatory states (homeostasis) and adjusts action to anticipated needs (allostasis). It also encompasses a local neural loop in which signals from a higher processing level feed back to a lower-level map. We examine the dynamics of this inner loop after the sensory input of interest is switched off.

## 1.2. The semblion and its levels of organisation in the brain

A semblion is a layered associative memory structure formed through learning and composed of interconnected neuronal populations. Its connections encode associations among features that co-occurred in experience, allowing part of a pattern to recall a more complete pattern. A semblion representing an object can associate its appearance and texture with the context of its use and its significance to the organism. The mathematical model represents these properties in terms of a sensory prototype, a bodily and motivational context, and valence, the learned positive or negative significance of the object to the organism. The structure encoded in the connections can be reactivated. Its current activation is a transient state of that structure (Galus, 2024b, 2025; Galus & Starzyk, 2026, Section 5).

The functional levels of a semblion comprise processing stages associated with the same learned pattern. At lower levels, sensory maps retain modality specificity and local features such as edge position and orientation. At intermediate levels, populations combine such features into object parts, such as the outline of a handle. Higher-level populations can integrate co-occurring features into a representation of a familiar object and associate it with information from other senses and with context. Lateral connections allow features to be shared and related patterns to be associated. The resulting organisation is partly hierarchical (Galus, 2024b; Galus & Starzyk, 2026, Section 5.1).

A functional level of a semblion specifies what information a population represents and how it transforms that information within the circuit. A lower-level map may retain local features, and a higher-level representation may integrate features or information from several modalities. A higher level may therefore encompass populations in several areas and influence a lower-level map through multiple pathways. An anatomical layer of the neocortex, labelled I to VI, specifies the location of neurons and axon terminals within a given area. Level numbers in MEM denote functional roles and are independent of histological layer numbers. The two populations in this model simplify this distributed organisation.

In macaques, tracing projections between occipital areas revealed different patterns of axonal origin and termination. In the feedforward projections studied, fibres arose mainly from supragranular layers and terminated in or near layer IV. Feedback projections had a larger contribution from deep-layer origins and often terminated in layer I (Rockland & Pandya, 1979). Felleman and Van Essen (1991) compiled interareal connections in primate cortex, identifying a distributed hierarchy with feedforward, feedback and lateral projections. The quantitative analysis of Markov et al. (2014) showed graded differences in the laminar origins of projections and linked them to the hierarchical relationships between areas. These studies motivate distinguishing transmission directions in MEM and treating the hierarchy as a network of multiple pathways. Mapping a particular semblion to identified populations and connections remains a separate hypothesis to be tested.

## 1.3. Feedforward transmission and feedback reactivation

**Bottom-up transmission (FFS).** Receptors transduce a stimulus into a neural signal. The initial feedforward sweep (FFS) activates lower-level sensory maps, from which spikes travel along axons to neurons at the next level. Inputs converging on a cell summate over time. If excitation exceeds threshold in the presence of inhibition, the cell generates a spike. In this way, higher-level populations integrate information from multiple sources. In MEM, the activation pattern and context together favour selection of the best-matching semblion (Lamme & Roelfsema, 2000; Bruno & Sakmann, 2006; Galus & Starzyk, 2026, Section 5; Galus, 2027).

**Top-down transmission (RP).** An active higher-level population sends spikes along descending connections. The distribution of these spikes can alter activity in particular groups of neurons in the lower-level map. In MEM, this process is termed reprocessing (RP). If learning has shaped the connections, they may also reactivate a population encoding a feature temporarily unavailable to the receptors. In the cup example, the visible outline can cue the handle's location if it identifies the familiar cup and its orientation. We test for this reconstruction by measuring the activity associated with the handle in the lower-level map. In a reciprocally connected circuit, the reconstructed pattern can reactivate the higher level. A complete traversal of the loop comprises transmission in both directions and the associated delays (Galus, 2024b; Galus & Starzyk, 2026, Sections 3 and 6).

The feedback pathway allows a higher-level population to influence which part of the lower-level map is activated, even as the direct input corresponding to the feature weakens. In the scalar model, the delay approximates the total transmission time between populations, damping describes the rate of response decay, and gain determines how effectively the corresponding feature channel can be reactivated.

Studies using several approaches support the selectivity of feedback transmission. In macaques, reversible inactivation of a higher visual area altered responses associated with figure–ground discrimination in neurons of early visual areas (Hupé et al., 1998). In humans, Muckli et al. (2015) used high-resolution fMRI and activity-pattern analysis. In the part of V1 representing an occluded region of the image, information about the visible portion of the scene was most readily decoded from superficial cortical depth bins. This finding shows that signals measured in V1 can contain contextual information even in the absence of direct input corresponding to the occluded region. The fMRI readout measures a spatial activity pattern. Resolving successive cycles of spiking activity requires higher temporal resolution. In macaques, Tomita et al. (1999) also showed that signals from prefrontal cortex can activate neurons in temporal cortex that carry information about a previously learned association in the absence of direct visual input corresponding to that content.

In mice, focal activation of projection terminals from cingulate cortex in V1 enhanced responses at the activation site and suppressed responses in the surround. Central facilitation depended on VIP-expressing interneurons, while surround suppression was associated primarily with somatostatin-expressing interneurons (Zhang et al., 2014). In mice, feedback from higher visual areas has also been shown to contribute to V1 responses to stimulation outside the classical receptive field (Keller et al., 2020). Together, these findings motivate considering **where projections terminate, how local circuits are organised and when spikes arrive** in determining which feature is enhanced. In the simulation, we therefore vary the feedback targets and the dispersion of delays while preserving connection weights. The inhibitory neurons represent local inhibitory effects. Distinguishing interneuron classes would require a more detailed model.

Through feedback, a learned semblion can reactivate a feature missing from the input in the lower-level map. Such reconstruction is the basis of the hypothesis of secondary perception. MEM relates the content of experience to the reconstructed sensory pattern and its coupling to the organism's interoceptive state (Galus, 2024a, 2026; Galus & Starzyk, 2026, Section 6). We therefore use two neural readouts to investigate the loop dynamics. The first measures the duration or amplitude of sustained activity after input offset. The second tests whether the pattern corresponding to the target feature is reconstructed in the lower-level map.

Reconstructed content can influence a conscious response if it remains available when an action is selected. If the cup is briefly occluded, for example, the reconstructed location of the handle may help correct the grip. In MEM, selection of an action programme depends on a state that incorporates a representation of the situation, the bodily and motivational context, and the organism's current needs (Galus & Starzyk, 2026, Eq. (19)). The loop studied here models the availability over time of one of these components, the feature representation. Its contribution to experience and action selection can be tested by comparing the neural readout with reports of experiential content and with behaviour following intervention in the feedback pathway.

## 1.4. From the MEM equations to a feedback loop with delay

In the basic analysis, we assume that the time of input offset is known. We consider one pattern subject to positive feedback and hold the state of the rest of the system fixed during the trial. Autonomous persistence means that an active state is maintained after the external drive is removed with parameters held constant. A transiently sustained response may also result from slow subthreshold decay, residual input or a change in gain. We measure the duration of activation and the identity of the feature reconstructed in the lower-level map separately.

We start from the discrete model of Galus and Starzyk (2026, Eq. (1))[2]. The update rule for unit $i$ at level l is given below.

$$h_i^{(\mathrm{l})}(t + \Delta t) = f_i^{(\mathrm{l})}\left(A_i^{ff,\mathrm{l}}(t) + A_i^{lat,\mathrm{l}}(t) + A_i^{fb,\mathrm{l}}(t) + A_i^{int,\mathrm{l}}(t) + A_i^{ctx,\mathrm{l}}(t) + \theta_i^{(\mathrm{l})}\right). \tag{1}$$

The symbol $h_i^{(\ell)}(t)$ denotes the activation of functional unit $i$ at level $\ell$ and time $t$, and $f_i^{(\ell)}$ is its response function. We denote the update step of the original model by $\Delta t$. The successive terms describe feedforward, lateral, feedback, interoceptive and contextual contributions, and $\theta_i^{(\ell)}$ is a threshold or baseline offset. We represent spikes and delays explicitly for the selected weight blocks $W^{\mathrm{ff},\ell}$ and $W^{\mathrm{fb},\ell}$. Within each condition, we hold fixed the context $b(t)$, the interoceptive signals $y_r(t)$, where $r$ indexes interoceptive channels, the regulatory state and the learned associations $L_{mn}$ between semblions $m$ and $n$. A change in the context or the organism's state can shift the circuit's operating point.

---

[2] Equations (1), (13) and (14) retain the notation and numbering of the mathematical model of Galus and Starzyk (2026). See the paragraph headed “Notation”.

In MEM, a semblion $S_m = (\mu_m, \rho_m, v_m)$ comprises a perceptual prototype, a bodily and motivational context, and valence (Eq. (5)). The activation share $a_m(t)$ is determined by the competition rule in Eq. (9). Equation (12) defines the set of dominant representations $W(t)$. Equations (13) and (14) retain the original numbering for reconstruction and fusion with the input.

$$\hat{h}_{sens}(t) = \sum_{m \in W(t)} a_m(t)\mu_m. \tag{13}$$

$$h_{sens}^{eff}(t) = (1 - \lambda)h_{sens}^{ff}(t) + \lambda\hat{h}_{sens}(t). \tag{14}$$

Equation (13) specifies **which content** is to be reconstructed. Testing the prediction at the circuit level requires an independent measure of the reconstructed pattern. We assess correspondence to the prototype in the lower-level map using a decoder trained on presentations of the feature. Sustained activity in the higher-level population is a separate outcome. In the spiking test, feedforward transmission can operate even when feedback is weakened. This allows feedforward transmission (FFS) and reconstruction via feedback (RP) to be distinguished experimentally. Under the broader MEM hypothesis, drawing conclusions about phenomenal experience would also require perceptual data and measurements of interoceptive coupling.

In Eqs. (13)–(14), $\hat{h}_{\text{sens}}(t)$ is the pattern reconstructed from the prototypes, $h_{\text{sens}}^{\text{ff}}(t)$ is the feedforward representation, and $h_{\text{sens}}^{\text{eff}}(t)$ is the representation obtained by combining the two. The dimensionless weight $\lambda \in [0,1]$ specifies the contribution of reconstruction to the fused representation. The gain $k_{\text{eff}}$ in Eq. (R1) has units of inverse time and depends on transmission in both directions and on the decay of the lower-level population response. If $\lambda$ alters feedback efficacy in a particular implementation, we include its effect when estimating feedback at the operating point.

**Notation.** Equations (1), (5), (9), (10)–(14) and (17) retain their numbering from the original MEM model. Equations introduced here are numbered consecutively with the prefix R. Equations (R8a) and (R8b) form one system. In Eq. (17) of the original MEM model, $\eta(t)$ is the modulated learning rate, and $\kappa$ controls the strength of its modulation by affect. In the local model, $d_{\text{RP}}$ and $k_{\text{RP}}$ denote the decay rate and baseline loop gain, $x_{\text{RP}}$ is the scalar activation, $m_{\text{RP}}$ is the trace, and $g_{\text{ad}}$ is the adaptation state.

**From architecture to dynamics.** Equation (1) specifies the sources of activation at each level. For two adjacent levels, feedforward transmission from the lower to the higher level passes through block $W^{ff,\text{l}+1}$, and feedback from the higher to the lower level passes through $W^{fb,\text{l}}$. Equation (13) specifies the pattern recalled by the active semblion, and Eq. (14) gives its contribution to the representation after fusion with the sensory input. This distinction allows us to ask **whether the loop sustains activity** and **whether it retains the target content**.

In Section 4, we derive an approximation of the dynamics in three steps. First, we select one measurable component of the response at each level from their update equations (R7). We then approximate the evolution of these components by continuous-time dynamics with decay and explicit transmission delays (R8a and R8b). When the lower-level population responds on a shorter timescale than the loop mode under study, its response can be approximated as in (R9). This yields Eq. (R1), analysed in Section 2. The assumed saturation function and effective delays approximate the dynamics of the local circuit. Equation (14) specifies how signals are fused at a given moment. Predicting the decay time therefore requires the dynamics of Eqs. (R8a) and (R8b). In Section 4.3, we retain the memory of the lower-level filter and allow for inhibitory coupling. The spiking simulation in Section 5 provides a separate implementation with learned connections and explicit delays.

## 2. Scalar feedback loop with delay

Let $x_{\mathrm{RP}}$ be the dimensionless deviation of the amplitude of the selected pattern from baseline. Near baseline, we approximate the free response by first-order decay. After one traversal of the loop, a fraction of the earlier activity of the same pattern is fed back, with a delay determined by the transmission time. We represent the bounded population response by a saturation function that is approximately linear for small deviations. Equation (R1) combines decay, delayed feedback and external drive.

$$\dot{x}_{\mathrm{RP}}(t) = -d_{\mathrm{RP}} x_{\mathrm{RP}}(t) + k_{\mathrm{eff}}(t) \mathcal{R}_{\mathrm{sat}}\big(x_{\mathrm{RP}}(t - \tau_{\mathrm{RP}})\big) + I_{\mathrm{RP}}(t). \tag{R1}$$

$$\mathcal{R}_{\mathrm{sat}}(x) = \frac{x}{1+|x|/x_{\mathrm{sat}}}, \qquad k_{\mathrm{eff}}(t) = k_{\mathrm{RP}} g_{\mathrm{ad}}(t). \tag{R2}$$

The parameters $d_{\mathrm{RP}} > 0$ and $k_{\mathrm{RP}} \geq 0$ have units of inverse time. The parameter $\tau_{\mathrm{RP}} \geq 0$ is the round-trip delay, $g_{\mathrm{ad}} \in [0,1]$ is a dimensionless multiplier, and $x_{\mathrm{sat}} > 0$ sets the saturation scale. The effective drive $I_{\mathrm{RP}}(t)$ has units of amplitude per unit time. For positive input, we focus on the positive solution branch. The negative branch of the symmetric equation describes deviations of the opposite sign. Solving the equation requires a history of activation over an interval of length $\tau_{\mathrm{RP}}$.

**Stability threshold of the resting state.** With the input switched off and $k_{\mathrm{eff}}$ held fixed, linearisation about zero yields the characteristic equation

$$z + d_{\mathrm{RP}} = k_{\mathrm{eff}} e^{-z\tau_{\mathrm{RP}}}. \tag{R3}$$

In Eq. (R3), $z \in \mathbb{C}$ is the complex evolution rate of a small perturbation of the form $e^{zt}$, expressed in $\mathrm{s}^{-1}$. Its real part describes growth or decay, and its imaginary part gives the angular frequency.

If $k_{\mathrm{eff}} < d_{\mathrm{RP}}$, no root can satisfy $\mathrm{Re} z \geq 0$ because the modulus of the left-hand side is at least $d_{\mathrm{RP}}$, while that of the right-hand side is at most $k_{\mathrm{eff}}$. The resting state is locally asymptotically stable. Since $|\mathcal{R}_{\mathrm{sat}}(x)| \leq |x|$, the same bound ensures that any solution with a bounded initial history decays in the unforced subthreshold model. Indeed, one can choose a positive decay rate $b$ small enough that $b + k_{\mathrm{eff}} e^{b\tau_{\mathrm{RP}}} < d_{\mathrm{RP}}$. A suitably scaled exponential with decay rate $b$ then bounds the magnitude of the response. When $k_{\mathrm{eff}} > d_{\mathrm{RP}}$, the function $z + d_{\mathrm{RP}} - k_{\mathrm{eff}} e^{-z\tau_{\mathrm{RP}}}$ changes sign along the non-negative real axis. The positive root implies that the zero equilibrium is unstable. At equality there is a zero root. For the saturation function used here, activity still decays, although the linearisation yields no exponential decay rate. The unforced solution is bounded, and the integral form of the equation implies that the limit superior of the activation magnitude as time tends to infinity, denoted by $U$, satisfies $U \leq \mathcal{R}_{\mathrm{sat}}(U)$. For any $U > 0$, the right-hand side is smaller than $U$, which leaves $U = 0$. This threshold result applies to a single positive feedback loop. The delay still influences the time course of the response (see Hayes, 1950, for the classic analysis).

**Active state.** For $k_{\mathrm{eff}} > d_{\mathrm{RP}}$, the equilibrium equation and its linearisation give

$$|x_{\mathrm{RP}}^{*}| = x_{\mathrm{sat}} \left( \frac{k_{\mathrm{eff}}}{d_{\mathrm{RP}}} - 1 \right), \qquad \dot{w}(t) = -d_{\mathrm{RP}} w(t) + \frac{d_{\mathrm{RP}}^{2}}{k_{\mathrm{eff}}} w(t - \tau_{\mathrm{RP}}), \tag{R4}$$

where $w = x_{\mathrm{RP}} - x_{\mathrm{RP}}^{*}$. Since $d_{\mathrm{RP}}^{2}/k_{\mathrm{eff}} < d_{\mathrm{RP}}$, the argument for Eq. (R3) establishes **local stability of the non-zero equilibria for any finite, constant delay**. With the specified saturation function and constant positive feedback, increasing the delay alone preserves the stability of these equilibria. For a non-negative initial history, an input that induces positive $x_{\mathrm{RP}}$ leads to the positive equilibrium after the drive is removed, provided the gain stays above threshold. Once the response has remained positive throughout the delay interval, a constant between zero and $x_{\mathrm{RP}}^{*}$ can be chosen as a lower barrier, and a sufficiently large constant serves as an upper barrier. By monotonicity of $\mathcal{R}_{\mathrm{sat}}$ and the integral form of the equation, the limit inferior of activation as time tends to infinity, denoted by $L$, satisfies $d_{\mathrm{RP}} L \geq$ $k_{\mathrm{eff}}\mathcal{R}_{\mathrm{sat}}(L)$. The corresponding limit superior, denoted by $U$, satisfies $d_{\mathrm{RP}}U \leq k_{\mathrm{eff}}\mathcal{R}_{\mathrm{sat}}(U)$. Since $L > 0$, these bounds imply $L = U = x_{\mathrm{RP}}^{*}$. This result holds for positive histories and fixed parameters. The model has no parameter regime in which the resting state and the positive active state are both locally stable. Evidence of such bistability would require extending the dynamics, for example by introducing competition or a nonlinear mechanism that engages feedback.

## 3. Persistence of activity and durability of the memory trace

Ongoing activation describes the network state within a single trial. A memory trace becomes apparent on a subsequent trial, for example when the same cue more readily reactivates a previously activated pattern. For a brief episode in a fixed context, before the trace saturates, we adopt a linear approximation. Positive activation then contributes to the trace in proportion to its amplitude and duration. Equation (R5) expresses the increment as the integral of activation. Establishing whether this index tracks changes in memory connections requires an independent measurement.

$$\dot{m}_{\mathrm{RP}}(t) = \nu_{\mathrm{RP}} x_{\mathrm{RP}}(t), \qquad m_{\mathrm{RP}}(T_{\mathrm{act}}) - m_{\mathrm{RP}}(0) = \nu_{\mathrm{RP}} \int_{0}^{T_{\mathrm{act}}} x_{\mathrm{RP}}(t)\,dt. \tag{R5}$$

The coefficient $\nu_{\mathrm{RP}}$ denotes the increase in the trace per unit time at unit activation, and $T_{\mathrm{act}}$ is the duration of the episode or observation. The trace $m_{\mathrm{RP}}$ is expressed in a chosen calibration unit. With dimensionless $x_{\mathrm{RP}}$, the units of $\nu_{\mathrm{RP}}$ are trace units per second. Constant activation close to $x_{\mathrm{RP}}^{*}$ yields an increment approximately proportional to $x_{\mathrm{RP}}^{*}T_{\mathrm{act}}$. Termination of the episode must be associated with attenuation of feedback, a change in context or a separate intervention. A persistent state at fixed parameter values does not by itself bound the integral.

In the stable linearised regime, with $k_{\mathrm{eff}}$ constant, zero history before the drive and an input impulse of area $Q_{\mathrm{RP}} = \int_{0}^{\infty} I_{\mathrm{RP}}(t)\,dt$, integration of the linearised Eq. (R1) gives

$$m_{\mathrm{RP}}(\infty) - m_{\mathrm{RP}}(0) = \frac{\nu_{\mathrm{RP}} Q_{\mathrm{RP}}}{d_{\mathrm{RP}} - k_{\mathrm{eff}}}, \qquad 0 \leq k_{\mathrm{eff}} < d_{\mathrm{RP}}. \tag{R6}$$

With zero initial history, the integral of delayed activation equals that of the unshifted activation. With feedback disabled, the denominator reduces to $d_{\mathrm{RP}}$. Positive subthreshold feedback can increase the total exposure to activation even when activity eventually decays. Near the threshold, the result is sensitive to the finite observation window, saturation and variation in the adaptation state.

In MEM, consolidation of the associations $L_{mn}$ depends on co-activation $a_m a_n$, decay $\gamma_L$ and the modulated learning rate $\eta_L(t)$ (Eqs. (10)–(11)). We propose $m_{\mathrm{RP}}$ as a **local index of exposure that may promote consolidation**. Its relationship to increases in selected $L_{mn}$ can be tested with the context fixed and with a separate measure of memory after activation ceases. For repeated episodes with comparable integrated activation, summable increments, such as geometrically decreasing increments, produce a finite trace. Decreasing increments alone do not ensure boundedness. For example, positive increments inversely proportional to the current trace can produce unbounded growth of the order of the square root of the number of repetitions. A prescribed upper bound can be enforced by an update rule that reduces the increment as the trace approaches the bound and keeps the updated trace within the admissible range. Clipping any excess provides another option. Whether consolidation lowers the threshold for reactivation should be tested separately by measuring reactivation after a delay while controlling cue strength.

## 4. Two-level dynamics and readout of the reconstructed feature

Both readouts correspond to selected components of the same semblion. The population at the higher level represents the recognised associative pattern. In the lower-level map, we look for the activity pattern corresponding to a particular sensory feature. In the brain, the levels described in Section 1.2 may involve additional populations and intermediate stages. Here we approximate their contribution using effective transmission gains and delays between the two observed populations.

Let $\mathrm{l}$ denote the lower-level sensory map and $\mathrm{l}+1$ the populations that encode higher-level representations. In calibration trials with the full stimulus, we determine two readout weight vectors, $\mathbf{p}_m$ for the lower-level map and $\mathbf{q}_m$ for the higher-level population. We fix the weights and normalisation before testing. We project deviations from the baseline activity $\mathbf{h}_0$ onto the corresponding readout patterns.

$$x_m^{\mathrm{lo}}(t) = \mathbf{p}_m^{\mathsf{T}}\left(\mathbf{h}^{(\mathrm{l})}(t) - \mathbf{h}_0^{(\mathrm{l})}\right), \qquad x_m^{\mathrm{hi}}(t) = \mathbf{q}_m^{\mathsf{T}}\left(\mathbf{h}^{(\mathrm{l}+1)}(t) - \mathbf{h}_0^{(\mathrm{l}+1)}\right). \tag{R7}$$

If this pattern dominates the response over the range of interest, we take $x_{\mathrm{RP}} \simeq x_m^{\mathrm{hi}}$. We use the readout $x_m^{\mathrm{lo}}$ to test feedback-mediated reconstruction independently. The two directions of coupling correspond to the blocks $W^{ff,\mathrm{l}+1}$ and $W^{fb,\mathrm{l}}$ in Eq. (1).

**Projection of the discrete update equation (1).** We select a reference state and two patterns of activity deviations, $\mathbf{u}_m^{\mathrm{lo}}$ and $\mathbf{u}_m^{\mathrm{hi}}$. We normalise them with respect to the readouts in Eq. (R7) so that $\mathbf{p}_m^{\mathsf{T}}\mathbf{u}_m^{\mathrm{lo}} = \mathbf{q}_m^{\mathsf{T}}\mathbf{u}_m^{\mathrm{hi}} = 1$. In the local approximation, activity at each level varies predominantly along its selected pattern. The blocks $\mathbf{M}_{\mathrm{lo,lo}}$ and $\mathbf{M}_{\mathrm{hi,hi}}$ are the derivatives of the one-step update map with respect to activity at the corresponding level. The blocks governing transmission between levels are obtained by composing the connection weights with the derivatives of the target level's response function at the operating point.

The notation $\mathrm{D}f^{(\ell)}$ denotes the Jacobian of the response function of level $\ell$ evaluated at the chosen operating point.

$$\mathbf{M}_{\mathrm{ff}} = \mathrm{D}f^{(\mathrm{l}+1)}\, W^{ff,\mathrm{l}+1}, \qquad \mathbf{M}_{\mathrm{fb}} = \mathrm{D}f^{(\mathrm{l})}\, W^{fb,\mathrm{l}}.$$

We subtract the projection at the current step from the projected update in Eq. (1) and divide by $\Delta t$. We use the continuous-time approximation when $\Delta t$ is short relative to the timescale of the mode under study and the two selected directions of deviation suffice to describe its local dynamics. The projection of the one-step map onto these directions is then close to the identity, with a first-order correction in $\Delta t$. The transmission delays between levels are measured or specified separately. This gives the following decay rates and gains.

$$d_{\mathrm{lo}} \simeq \frac{1 - \mathbf{p}_m^{\mathsf{T}}\mathbf{M}_{\mathrm{lo,lo}}\mathbf{u}_m^{\mathrm{lo}}}{\Delta t}, \qquad d_{\mathrm{hi}} \simeq \frac{1 - \mathbf{q}_m^{\mathsf{T}}\mathbf{M}_{\mathrm{hi,hi}}\mathbf{u}_m^{\mathrm{hi}}}{\Delta t}.$$

$$b_{\mathrm{ff}} \simeq \frac{\mathbf{q}_m^{\mathsf{T}}\mathbf{M}_{\mathrm{ff}}\mathbf{u}_m^{\mathrm{lo}}}{\Delta t}, \qquad b_{\mathrm{fb}} \simeq \frac{\mathbf{p}_m^{\mathsf{T}}\mathbf{M}_{\mathrm{fb}}\mathbf{u}_m^{\mathrm{hi}}}{\Delta t}.$$

We assume that the free response decays at each level and that the selected pattern is subject to positive feedback. The transmission terms are linear for small deviations. For larger deviations, we approximate the response by applying the saturation function in Eq. (R2) to the feedback pathway. Its derivative at baseline is one. This yields the continuous-time Eqs. (R8a) and (R8b).

$$\dot{x}_m^{\mathrm{lo}}(t) = -d_{\mathrm{lo}} x_m^{\mathrm{lo}}(t) + b_{\mathrm{fb}} \mathcal{R}_{\mathrm{sat}}\left(x_m^{\mathrm{hi}}(t - \tau_{\mathrm{fb}})\right) + I_{\mathrm{lo}}(t), \tag{R8a}$$

$$\dot{x}_m^{\mathrm{hi}}(t) = -d_{\mathrm{hi}} x_m^{\mathrm{hi}}(t) + b_{\mathrm{ff}} x_m^{\mathrm{lo}}(t - \tau_{\mathrm{ff}}) + I_{\mathrm{hi}}(t). \tag{R8b}$$

Here $d_{\mathrm{lo}}, d_{\mathrm{hi}} > 0$ are the readout decay rates, $b_{\mathrm{ff}}, b_{\mathrm{fb}} \geq 0$ are the effective gains in the respective directions, and $\tau_{\mathrm{ff}}, \tau_{\mathrm{fb}} \geq 0$ are the associated transmission delays. After normalising both readouts to a common dimensionless scale, $d_{\mathrm{lo}}$, $d_{\mathrm{hi}}$, $b_{\mathrm{ff}}$ and $b_{\mathrm{fb}}$ are expressed in units of inverse time. The external drives $I_{\mathrm{lo}}$ and $I_{\mathrm{hi}}$ have units of the corresponding readout per unit time. Estimating the projections of the response blocks requires perturbations in both directions. For slow adaptation, we write $b_{\mathrm{fb}} = b_{\mathrm{fb},0} g_{\mathrm{ad}}$, where $b_{\mathrm{fb},0}$ is the feedback gain at $g_{\mathrm{ad}} = 1$.

After the inputs are switched off and the initial free response has decayed, the lower-level population acts as a filter with a memory timescale of order $1/d_{\mathrm{lo}}$. If this timescale is short relative to the timescale on which the feedback signal changes, Eq. (R8a) gives the following approximation.

$$x_m^{\mathrm{lo}}(t) \simeq \frac{b_{\mathrm{fb}}}{d_{\mathrm{lo}}} \mathcal{R}_{\mathrm{sat}} \left( x_m^{\mathrm{hi}}(t - \tau_{\mathrm{fb}}) \right).$$

Substituting this response into Eq. (R8b), with the feedforward transmission delay included, yields Eq. (R1) after input offset and gives the following parameter relations.

$$d_{\mathrm{RP}} = d_{\mathrm{hi}}, \qquad k_{\mathrm{eff}} \simeq \frac{b_{\mathrm{ff}} b_{\mathrm{fb}}}{d_{\mathrm{lo}}}, \qquad \tau_{\mathrm{RP}} \simeq \tau_{\mathrm{ff}} + \tau_{\mathrm{fb}}. \tag{R9}$$

The last relation neglects the additional memory of the filter. Both variables must be retained if the lower level responds slowly. For constant coefficients and two readouts coupled by positive feedback, linearisation of the full system gives the following characteristic equation.

$$(z + d_{\mathrm{lo}})(z + d_{\mathrm{hi}}) = b_{\mathrm{ff}} b_{\mathrm{fb}} e^{-z(\tau_{\mathrm{ff}} + \tau_{\mathrm{fb}})}. \tag{R10}$$

The threshold for this two-level mode is $b_{\mathrm{ff}} b_{\mathrm{fb}} = d_{\mathrm{lo}} d_{\mathrm{hi}}$. Below threshold, for $\mathrm{Re} z \geq 0$ the modulus of the left-hand side is larger than the maximum modulus of the right-hand side. Above threshold, a positive real root exists. For example, with decay rates of $200$ and $50$ per second and feedforward gain of $120$ per second, increasing feedback gain from $60$ to $100$ per second raises the ratio of the product of the gains to the product of the decay rates from $0{,}72$ to $1{,}20$. This crosses the threshold with the delays held fixed. These values illustrate the structure of the equation. The operating point, parameters and validity of the single-pattern approximation must be established for the circuit under study.

## 4.1. From the prototype to a measure of reconstruction

Let $\mathcal{P}_l$ be a linear operator that maps the reconstructed pattern in Eq. (13) to the coordinates of the recorded lower-level sensory map. Over the range considered, the operator is independent of time and system state and is the same in all conditions being compared. If the pattern and the recorded map use the same coordinates, we take $\mathcal{P}_l = I$. In independent trials with physical presentations of features B and C, we fit readouts $\mathbf{p}_B$ and $\mathbf{p}_C$ and place them on a common scale. We can derive the readouts from differences in mean responses or train a linear decoder. After calibration, we freeze the weights and specify the time window and reconstruction criterion in advance.

In a trial in which the feature is occluded, the observed readout $D_{BC}$ measures the degree to which the pattern for B predominates over that for C. We compute the predicted feedback contribution $D_{BC}^{\mathrm{RP}}$ from Eqs. (13) and (14), with $\lambda$ fixed and feedforward input matched. The symbol $\Delta$ denotes the difference from an appropriate baseline condition with the same input. For trials with varying $\lambda$, we compare the full expression in Eq. (14).

$$D_{BC}(t) = (\mathbf{p}_B - \mathbf{p}_C)^{\mathsf{T}} \Delta \mathbf{h}^{(\mathrm{l})}(t), \qquad D_{BC}^{\mathrm{RP}}(t) = \lambda (\mathbf{p}_B - \mathbf{p}_C)^{\mathsf{T}} \mathcal{P}_{\mathrm{l}} \, \Delta \hat{h}_{sens}(t). \tag{R11}$$

In Eq. (R12), we compute the directional derivative along the perturbation $\mathbf{h}^{(\ell+1)} = \mathbf{h}_*^{(\ell+1)} + \varepsilon \mathbf{u}_m^{\mathrm{hi}}$, where $\mathbf{h}_*^{(\ell+1)}$ is the higher-level population state at the operating point. Under the normalisation $\mathbf{q}_m^{\mathsf{T}} \mathbf{u}_m^{\mathrm{hi}} = 1$, a change in $\varepsilon$ corresponds to a change in $x_m^{\mathrm{hi}}$ in Eq. (R7). We hold the remaining state components, $\lambda$, the prototypes $\mu_n$ and the set of dominant semblions $W = W(t_0)$ fixed at the reference time $t_0$. The index $n$ runs over this set. In a perturbation experiment, this condition specifies the direction of the test.

$$\frac{\partial D_{BC}^{\mathrm{RP}}}{\partial x_m^{\mathrm{hi}}} = \lambda(\mathbf{p}_B - \mathbf{p}_C)^{\mathsf{T}} \mathcal{P}_{\mathrm{l}} \sum_{n \in W} \mu_n \frac{\partial a_n}{\partial x_m^{\mathrm{hi}}}. \tag{R12}$$

The derivatives of the activation shares can be computed from a specified selection rule or estimated from independent perturbation trials. Equation (R12) predicts the reconstructed content and its local change. Converting this readout to gain per unit time in Eq. (R8a) also requires characterising the lower-level map's response to feedback. If hard selection yields one winner with an activation share of one, Eq. (13) gives a fixed pattern while the winner and $\lambda$ remain constant. For its amplitude to depend on activation, the model then requires an explicit output gate or soft competition. If the winner changes, we test the reconstructed feature directly, beyond the range of a single linearisation.

For a pattern-specific readout from Eq. (R7), one can measure how long it remains above a threshold established in blank trials. The spiking simulation (Section 5.2) uses a separate measure, whether the mean firing rate of excitatory neurons in the higher-level population H exceeds a threshold in a specified window. We measure selectivity independently using $D_{BC}$ and the accuracy of feature decoding in the lower-level map. Changing the cue should reverse the sign of the contrast even at similar mean activity in H. We compare this outcome with conditions without feedback, with non-selective feedback and with matched total excitation.

## 4.2. Conditional comparison of local stability thresholds

In Eq. (R1), $k_{\mathrm{eff}}$ has units of inverse time. In the discrete language map (Galus & Veselov, 2026, §§16.2–16.5, Eqs. (71)–(74)), $\lambda_{\mathrm{rec}}$ is a dimensionless multiplier of the reconstruction fed into the next step. That experiment evaluated the map in computational steps, with no separate relaxation timescale. We relate the parameters through a common **local stability criterion** corresponding to a zero growth rate of a small perturbation along the mode under study.

Let $G(\lambda_{\mathrm{rec}})$ be the Jacobian of one update of the unforced map along the reference-state branch being tracked. Let $\mu_{\mathrm{dom}} > 0$ denote the real multiplier of the mode under study. If it is dominant in modulus and corresponds to the selected content readout, it can be compared with the real dominant root $r$ of Eq. (R3). After independently calibrating the time per step $\Delta t_{\mathrm{map}}$, matching the change in perturbation amplitude over one step gives

$$\mu_{\mathrm{dom}} = e^{r \Delta t_{\mathrm{map}}}, \qquad r = \frac{\ln \mu_{\mathrm{dom}}}{\Delta t_{\mathrm{map}}}. \tag{R13}$$

Substituting this exponent into the characteristic equation $r + d_{\mathrm{RP}} = k_{\mathrm{eff}} e^{-r \tau_{\mathrm{RP}}}$ gives the equivalent small-signal gain for the specified damping and delay.

$$k_{\mathrm{eff}}^{\mathrm{eq}} = \left( d_{\mathrm{RP}} + \frac{\ln \mu_{\mathrm{dom}}}{\Delta t_{\mathrm{map}}} \right) \exp\left( \tau_{\mathrm{RP}} \frac{\ln \mu_{\mathrm{dom}}}{\Delta t_{\mathrm{map}}} \right). \tag{R14}$$

For $\mu_{\mathrm{dom}} = 1$, we obtain $r = 0$ and $k_{\mathrm{eff}}^{\mathrm{eq}} = d_{\mathrm{RP}}$. For the positive feedback loop, this relationship is increasing over the range $r \geq -d_{\mathrm{RP}}$. More rapid decay would yield a negative gain in the formula. A zero multiplier requires a separate account of decay in one step. A negative or complex multiplier requires information about sign reversal or phase. The spectral radius $\rho(G) = \max_j |\mu_j(G)|$, where $\mu_j(G)$ are the eigenvalues of the Jacobian, gives the largest modulus of the multipliers. For a differentiable map, $\rho(G) < 1$ ensures local asymptotic stability of the fixed point. At $\rho(G) = 1$, linearisation alone leaves stability undetermined. Comparing corresponding modes also requires agreement in the readout direction, reference state and timescale.

In Eq. (74) of the Galus and Veselov (G&V) manuscript, $\lambda_{\mathrm{rec}}$ explicitly multiplies a matrix in which the derivatives of the softmax and gating functions depend on the state reached. We denote the remaining matrix product by $K_{\mathrm{map}}(\lambda_{\mathrm{rec}})$. If $K_{\mathrm{map}}$ is constant and $\beta$ is its positive dominant multiplier, the critical value is $\lambda_{\mathrm{rec}}^{*} = 1/\beta$. As the state changes, one must track $G = \lambda_{\mathrm{rec}} K_{\mathrm{map}}(\lambda_{\mathrm{rec}})$ along the same branch and identify where the multiplier crosses $+1$. Comparing final states across conditions describes the effects of changing the parameter. The threshold for decoding a feature and that for initiating reverberation with a finite cue have separate measurement criteria.

**Illustrative conversion.** For two opposing prototypes with logits $\pm\lambda_{\mathrm{rec}} x/\tau_c$ and fixed temperature $\tau_c = 0{,}50$, the variable $x_n$ is the difference between their activation shares at a computational step. This difference evolves according to the map $x_{n+1} = \tanh(\lambda_{\mathrm{rec}} x_n/\tau_c)$. At its symmetric state, the multiplier is $\lambda_{\mathrm{rec}}/\tau_c$. For $d_{\mathrm{RP}} = 50\,\mathrm{s}^{-1}$, $\tau_{\mathrm{RP}} = 6\,\mathrm{ms}$ and an illustrative time step of 20 ms, we obtain multipliers of 0.70, 1.00 and 1.30, respectively, for $\lambda_{\mathrm{rec}} = 0{,}35,\ 0{,}50,\ 0{,}65$. The equivalent gains from Eq. (R14) are 28.90, 50.00 and 68.29 per second. Solving Eq. (R3) directly recovers the same growth rates. The example verifies the conversion and the shared criterion for a known branch. The time step and other parameter values are illustrative.

**Effect of varying the scalar loop gain.** With $d_{\mathrm{RP}} = 50\,\mathrm{s}^{-1}$ and $\tau_{\mathrm{RP}} = 6\,\mathrm{ms}$, solving Eq. (R3) for gains of 36, 45, 50, 55 and 60 per second gives dominant rates of −11.44, −3.93, 0.00, 3.77 and 7.40 per second. The positive equilibrium appears above 50 per second and reaches 0.10 and 0.20 of the saturation scale at the last two settings, respectively. At the critical point, the linear rate is zero and the nonlinear solution decays as described in Section 2.

**Effect of varying the multiplier in the language map.** In §16.5 of the G&V manuscript, increasing $\lambda_{\mathrm{rec}}$ from 0.35 to 0.90 raised post-delay accuracy from 71.74% to 76.52% and reduced correction accuracy from 71.64% to 13.04% in the second dataset. A reset on explicit correction yielded 77.39% correction accuracy, and the associative-latch control achieved 80.33% retention accuracy and 79.97% correction accuracy. In a separate no-cue test, the median $\rho(G)$ of the state reached fell from 0.574 at 0.20 to 0.0011 at 0.90, consistent with saturation of competition. Both values are below one. These results from the G&V manuscript describe the final states reached under the respective conditions. Locating the threshold for that map requires tracking a selected branch. Expressing it on a timescale in seconds also requires calibrating the duration of a step.

## 4.3. Memory of the lower-level map, inhibition and limits of the scalar reduction

Equation (R9) preserves the static gain of the loop. Rapid but finite relaxation of the lower-level population contributes an additional memory. For small perturbations, with adaptation fixed, zero initial deviation and no direct input to the lower-level map, eliminating its readout in the Laplace domain yields the feedback term

$$K(z) = \frac{b_{\mathrm{ff}} b_{\mathrm{fb}}}{z + d_{\mathrm{lo}}} e^{-z(\tau_{\mathrm{ff}} + \tau_{\mathrm{fb}})}. \tag{R15}$$

The pole of the lower-level filter lies at $-d_{\mathrm{lo}}$. For $|z| \ll d_{\mathrm{lo}}$, the expansion of the factor $(1 + z/d_{\mathrm{lo}})^{-1}$ agrees to first order with $e^{-z/d_{\mathrm{lo}}}$. An approximation that also preserves the first derivative of the feedback term therefore gives

$$K(z) \approx k_{\mathrm{eff}}\, e^{-z\tau_{\mathrm{RP}}^{(1)}}, \qquad \tau_{\mathrm{RP}}^{(1)} = \tau_{\mathrm{ff}} + \tau_{\mathrm{fb}} + \frac{1}{d_{\mathrm{lo}}}. \tag{R16}$$

Equation (R9) is a zeroth-order approximation. The additional term in Eq. (R16) describes the memory of the filter at low frequencies. Conduction delay remains a separate quantity to be measured. For a rapidly arriving spike packet, the transmission delays and the neuronal and synaptic dynamics must be modelled explicitly.

Adding inhibition or a second content channel allows negative feedback and coupling between patterns. At a fixed operating point, $\boldsymbol{\xi}(t)$ is the vector of deviations in the population readouts. The matrix $D_0$ is the Jacobian of the instantaneous contributions, and $D_j$ is the derivative block for the contributions with delay $\delta_j \geq 0$, where $j = 1, \ldots, J$ and $J$ is the number of delayed blocks. The vector $u(t)$ describes the imposed perturbation. The matrix $B_{\text{in}}$ distributes it among the state components so that $B_{\text{in}}u(t)$ has units of the corresponding readout per unit time. The linear response is described by

$$\dot{\boldsymbol{\xi}}(t) = D_0\boldsymbol{\xi}(t) + \sum_j D_j\, \boldsymbol{\xi}\left(t - \delta_j\right) + B_{\text{in}}u(t). \tag{R17}$$

In the characteristic condition, $I$ is the identity matrix in state space and $\parallel D_j \parallel_2$ is the matrix norm induced by the Euclidean norm.

The matrices $D_j$ contain derivatives of the delayed contributions at the given operating point and may contain negative entries. Stability is determined by the roots of the characteristic condition $\det\left[zI - D_0 - \sum_j D_j\, e^{-z\delta_j}\right] = 0$. If $D_0 = -\text{diag}(d_i)$, with every $d_i > 0$, a simple sufficient condition for stability is $\sum_j \parallel D_j \parallel_2 < \min_i d_i$. Indeed, for $\text{Re}z \geq 0$ the norm of the inverse of the diagonal part is at most $1/\min_i d_i$, and the delay factors have modulus at most one. A Neumann series establishes invertibility of the full matrix. Beyond this bound, stability remains undetermined.

In a negative feedback loop, stability can be lost at a non-zero frequency. Consider the scalar deviation $y(t)$ satisfying $\dot{y}(t) = -d\, y(t) - \gamma\, y(t - \delta)$, where $d$ is the decay rate and $\gamma$ is the magnitude of the feedback gain, both expressed in $\text{s}^{-1}$, and $\delta$ is the delay in seconds. For $\gamma > d > 0$ and increasing delay, the first crossing of the imaginary axis occurs at angular frequency $\omega_\star$ in radians per second and at critical delay $\delta_\star$.

$$\omega_\star = \sqrt{\gamma^2 - d^2}, \qquad \delta_\star = \frac{\arccos(-d/\gamma)}{\omega_\star}. \tag{R18}$$

The result follows by substituting $z = i\omega_\star$ into $z + d + \gamma e^{-z\delta} = 0$. The crossing points are separated by integer multiples of $2\pi/\omega_\star$. The system is stable at zero delay. At the first crossing, the real part of the derivative of the root with respect to the delay is $\omega_\star^2/[(1 + d\delta_\star)^2 + (\omega_\star\delta_\star)^2] > 0$. A delay can therefore destabilise a negative feedback loop. The threshold in Eq. (R10) applies to a single pattern with positive feedback. Equation (R18) illustrates a mathematical mechanism whose application to the circuit in Section 5 would require separate evidence.

Let $y_{\text{out}}(t) = C_{\text{out}}\boldsymbol{\xi}(t)$ be the measured output. The matrix $C_{\text{out}}$ selects and scales the readout, for example as a deviation in firing rate measured in Hz. At a stable operating point and with zero initial history, the transfer function from $u(t)$ to $y_{\text{out}}(t)$ is

$$G_{\text{io}}(z) = C_{\text{out}}\left[zI - D_0 - \sum_j D_j\, e^{-z\delta_j}\right]^{-1} B_{\text{in}}. \tag{R19}$$

On the axis $z = i\omega$, where $i$ is the imaginary unit and $\omega$ is the angular frequency, the transfer function describes the steady-state response to weak sinusoidal drive. After specifying the units and scales of the input and output, the frequency-domain gain of the specified pathway can be quantified by $\sup_{\omega\in\mathbb{R}} \parallel G_{\text{io}}(i\omega) \parallel_2$. For a matrix, $\|\cdot\|_2$ denotes the norm induced by the Euclidean norm, which equals the largest singular value. The spectral radius of the language map describes the evolution of small perturbations over many iterations. The transfer function additionally accounts for the input pathway and the readout. Determining the firing threshold in response to a finite spike packet requires measuring the threshold-dependent response.

### 4.4. Alignment of the two pathways and persistence of feature identity

We distinguish three observables. Activity persistence is the continuation of higher-level population activity after input offset. Momentary selectivity identifies which feature can then be decoded in the lower-level map. Persistence of feature identity means that the same feature is decoded across successive traversals of the loop over a specified time horizon. Different groups can be active while the mean activity across all higher-level neurons remains similar. We therefore distinguish the aggregate readout from the readouts for individual features.

To illustrate, we consider successive returns of the dominant packet and a fixed network state $s$ that includes excitability and connection efficacy. Let $\mathcal{R}_s$ denote effective feedback from the higher level to the lower-level map and $\mathcal{F}_s$ denote feedforward transmission. In cycle $n$, $\mathbf{x}_n^{\mathrm{hi}}$ describes the higher-level packet just before feedback transmission, and $\mathbf{x}_n^{\mathrm{lo}}$ describes the lower-level response after its arrival. The vector components are readouts for the B and C feature channels, measured in a window spanning the local packet at the corresponding level. The index $n$ counts successive returns of the packet, independently of the integration step. Transmission through the two pathways is approximated by

$$\mathbf{x}_n^{\mathrm{lo}} \simeq \mathcal{R}_s\left(\mathbf{x}_n^{\mathrm{hi}}\right), \qquad \mathbf{x}_{n+1}^{\mathrm{hi}} \simeq (\mathcal{F}_s \circ \mathcal{R}_s)\left(\mathbf{x}_n^{\mathrm{hi}}\right). \tag{R20}$$

Equation (R20) provides a framework for analysing feature identity. The simulation in Section 5 implements the full spiking dynamics, including delays, refractoriness and cell states. As the state changes, the effective mappings may also change. In the two-channel illustration, let $P$ swap B and C in the lower-level map, with $P^2 = I$. A swap confined to feedback yields the loop $\mathcal{F}_s \circ P \circ \mathcal{R}_s$. If the pathways were aligned before the swap, this loop can switch the dominant feature on each return. Swapping the corresponding feedforward sources gives $(\mathcal{F}_s \circ P) \circ (P \circ \mathcal{R}_s) = \mathcal{F}_s \circ \mathcal{R}_s$ in the idealised case, while changing the assignment of features in the lower-level map. We test this consequence in a control simulation of a network with heterogeneous neurons.

## 5. Spiking model with learned feature selection

### 5.1. Populations, dynamics and estimation of connection weights

We construct two levels, each with 40 excitatory and six inhibitory neurons. At the lower level, two groups of 20 cells represent features B and C. At the higher level, two groups of the same size represent associations of the cue with B and C. At each level, inhibitory neurons receive excitation from both groups and act on both through negative voltage jumps. In a test trial, a brief cue activates the higher-level population through an input representing a previously recognised signal. Neither B nor C receives direct stimulation at the lower level in that trial. The imposed cue stands in for the response of the preceding feedforward pathway, isolating the local loop that reconstructs the missing feature. Random excitatory connectivity, inhibition and cellular heterogeneity are standard features of spiking-network models (Brunel, 2000). The importance of temporally coincident inputs is supported by the studies of Bruno and Sakmann (2006) and Reyes (2003).

We denote the simulation time step by $h$, with default $h = 0{,}5\ \mathrm{ms}$. The index $i$ identifies the target neuron, $j$ identifies the source neuron, and $k$ counts the steps from trial onset. The variable $s_i[k]$ is a binary spike indicator. The quantity $n_{ij}$ is the synaptic delay in steps, and $J_{ij}$ is the signed voltage jump in mV. The quantities $U_i[k]$ and $V_i[k]$ are deviations of membrane potential from rest before threshold testing and after the update, respectively, both in mV. The membrane time constant $\tau_{\mathrm{mem},i}$ is in ms, and $V_{\mathrm{th},i}$ is the firing threshold above rest in mV. Outside the refractory period, the potential before threshold testing is

$$U_i[k] = e^{-h/\tau_{\mathrm{mem},i}} V_i[k-1] + E_i[k] + \sum_j J_{ij}\, s_j\left[k - n_{ij}\right]. \tag{R21}$$

The term $E_i[k]$ is the sum of voltage jumps in mV due to the cue and independent background input. We set $V_i[-1] = 0$ and $s_j[k] = 0$ for $k < 0$. Background events can occur from step 0. When $U_i[k] \geq V_{\text{th},i}$, we record $s_i[k] = 1$ and reset $V_i[k]$ to zero. After firing at step $k$, the neuron can fire again at step $k + r_i$, where $r_i$ is the individual refractory duration $\tau_{\text{ref},i}$ converted and rounded to a whole number of steps. During refractory steps, we discard inputs and hold the potential at rest. In a non-refractory step without a spike, $V_i[k] = U_i[k]$. We round physical delays to the nearest step, with a minimum of one step. In the numerical accuracy test, we vary $h$ while keeping the physical input timings and parameters fixed.

We determine connections between levels from training trials before the test simulation. Across 240 synthetic paired presentations, activation samples are binary, with probability 0.82 in the group matching the presentation and 0.18 in the other group. Conditional on the presentation, we sample independently across cells and levels. Positive covariance above the common background determines relative weights, and a random mask and normalisation determine their implementation.

$$A_{ij} = M_{ij} q_{ij} \left[ \max\{0, \widehat{\text{Cov}}(a_i, b_j)\} + c_0 \right], \qquad J_{ij}^{\text{dir}} = J_{\text{tot}}^{\text{dir}} \frac{A_{ij}}{\sum_{j'} A_{ij'}}. \tag{R22}$$

In Eq. (R22), $A_{ij}$ is the dimensionless weight before normalisation, and $a_i$ and $b_j$ are vectors of binary activations of the target and source cells in the training trials. The notation $\widehat{\text{Cov}}$ denotes the empirical covariance over the 240 paired presentations computed after mean subtraction and with denominator 240. We draw the binary mask $M_{ij}$ with an occupancy probability of 0.72, draw the multiplier $q_{ij}$ uniformly from 0.82 to 1.18, and use a dimensionless background weight of $c_0 = 0{,}024$. The index $\text{dir} \in \{\text{ff}, \text{fb}\}$ indicates the feedforward or feedback direction. The total excitatory voltage-jump budget $J_{\text{tot}}^{\text{dir}}$ per target neuron is 18.5 and 19.8 mV, respectively. We draw the mask and multipliers separately for each direction. The rule uses co-activation as in the MEM association updates in Eqs. (10)–(11). In this example, the connections are determined before the test simulation.

We sample membrane time constants from 8–12 ms, excitatory firing thresholds from 9.15–10.85 mV, inhibitory thresholds from 6.7–7.3 mV and refractory periods of 3.5, 4.0 or 4.5 ms. An individual connection from an excitatory to an inhibitory neuron produces a 0.63–0.85 mV jump, and the negative return jump from an inhibitory neuron has a magnitude of 0.18–0.37 mV. Nominal feedforward and feedback delays are 3 and 3.5 ms, respectively, with variation specified in the code. The background consists of independent Poisson events at a mean rate of 12 Hz per cell, each producing a 1.15 mV jump. These values specify a demonstration model. Applying it to a biological circuit would require estimating perturbation responses and delays and testing the instantaneous-jump synapse model, among other steps.

Without background input, small subthreshold perturbations of the quiescent state decay without eliciting spikes. In the simulation with background input, we use the distribution of responses in blank trials. Activation evoked by a finite cue and present in later windows indicates that the loop is active within that time horizon. Measurements in a finite window leave open the existence of an asymptotic attractor.

## 5.2. Readouts, control conditions and protocol

We calibrate the contrast separately for each network in 48 trials with direct presentation of feature B or C in the lower-level map and RP disabled. The vector $\mathbf{p}$ is the normalised difference between the mean firing rates for the two features in the 20–50 ms window. We test the decoder with fixed weights on 24 separate presentations. We use 32 blank trials to establish the baseline $\mathbf{r}_0$ and detection thresholds from the 65–125 ms window. We retain the calibration values for each network when shifting the analysis window. For the half-open window $W_{\text{obs}}$ measured in milliseconds from trial onset, the contrast is

$$D_{BC}^{\text{obs}}(W_{\text{obs}}) = \frac{\mathbf{p}^{\mathsf{T}}[\mathbf{r}_{\text{lo}}(W_{\text{obs}}) - \mathbf{r}_0]}{\sqrt{N_{\text{lo}}}}, \qquad \| \mathbf{p} \|_2 = 1. \tag{R23}$$

Here $\mathbf{r}_{\text{lo}}$ is the vector of firing rates in Hz and $N_{\text{lo}} = 40$ is the number of lower-level excitatory neurons. A positive raw contrast indicates that B predominates, and a negative contrast indicates that C predominates. In cue-relative comparisons, including Figure 1, we multiply the contrast by $c = +1$ for cue B and by $c = -1$ for cue C. We classify a feature as cue-consistent above the positive threshold and as opposite to the cue below the negative threshold of equal magnitude. The H readout is the mean firing rate of the 40 higher-level excitatory neurons in the specified window, pooled across both groups. For each measure, the threshold is the greater of 6 Hz and the corresponding 99th percentile of the calibration blank trials. We use absolute values to determine the contrast threshold. We estimate the false detection rate on new blank trials with RP enabled.

The working configuration was selected in pilot simulations. The reported protocol uses 16 other, independently sampled networks, with 24 paired trials per network, divided equally between B and C. The cue is presented from 20 to 45 ms. We evaluate the early H response in the 20–27 ms window, the primary outcome in the 65–125 ms window and the later response in the 175–225 ms window. All variants of each network receive the same input sequences and background. The variants differ in connectivity or transmission timing. The results are model estimates for the specified distribution of configurations, with uncertainty measured at the network level.

*Table 1. Control conditions and the mechanisms tested.*

| Condition | Circuit manipulation | Mechanism tested |
| --- | --- | --- |
| Intact | Learned connections and baseline delays | Magnitude and identity of the late response |
| No RP | Removal of feedback connections from H to the lower-level map before the cue | Response to the cue without feedback input |
| B/C swap | Exchange of the B and C targets in the feedback pathway | Dependence on target identity with weights preserved |
| Random map | Random permutation of targets regardless of feature | Dependence on topography with weights preserved |
| Delay dispersion | Dispersion of feedback delays up to ±3 ms around their baseline values | Dependence on temporal coincidence with weights preserved |
| Late RP cut | Removal of feedback inputs from 125 ms onwards, including inputs arriving after the cut | Causal contribution of the loop after its initiation |

Both permutations preserve the full distribution of outgoing weights from each H cell and carry each delay with its synapse. The timing control preserves each weight and the weighted mean delay before rounding to simulation steps. Rounding can shift this mean slightly. In the B/C swap, the feedforward pathway retains the weights learned in the original configuration. The swap therefore also changes subsequent traversals of the loop. We assess outcomes using the contrast in a specified window, allowing for successive reactivations of both features.

## 5.3. Simulation results

The early H response was the same in all variants at the reported precision (16.9 Hz). In the held-out direct-presentation trials, the decoder classified 384 of 384 presentations correctly. In 128 new blank trials with the intact circuit, neither late threshold was exceeded. These results depend on the stimuli and background level used in this model.

*Table 2. Percentages of trials with a mean H firing rate above threshold and with each feature decoded. Each percentage is based on 384 cued trials per condition. The primary window spans 65–125 ms and the later window 175–225 ms.*

| Condition | H above threshold, primary window (%) | Target feature (%) | Opposite feature (%) | H above threshold, later window (%) |
| --- | ---: | ---: | ---: | ---: |
| Intact | 90.4 | 90.4 | 0.0 | 90.4 |
| No RP | 0.0 | 0.0 | 0.0 | 0.0 |
| B/C swap | 90.1 | 0.0 | 83.1 | 90.1 |
| Random map | 14.1 | 0.3 | 0.0 | 14.1 |
| Delay dispersion | 37.8 | 38.3 | 0.0 | 33.1 |
| Late RP cut | 90.4 | 90.4 | 0.0 | 0.0 |

In the primary window, the intact circuit reconstructed the target feature in 347 of 384 trials. The mean H firing rate exceeded threshold in 90.4% of trials in the intact circuit and in 90.1% after the B/C swap. The difference was −0.3 percentage points (95% bootstrap interval, −2.9 to 2.3 percentage points). After the swap, the opposite feature was decoded in 319 of 384 trials. The mean H firing rates were 68.5 and 70.6 Hz, respectively. The bootstrap used 2,000 resamples of whole networks, with conditions paired within each network.

After the feedback-only swap, the readout depended on the placement of the window. Moving the window from 65–125 ms to 60–120 ms changed the result from 319 decodes of the opposite feature and none of the cue-consistent feature to 322 decodes of the cue-consistent feature and none of the opposite feature. The mean H firing rate exceeded threshold in 346 trials in both windows. In the later window of 175–225 ms, the cue-consistent feature was decoded in 240 trials. In 229 trials, the result changed from the opposite feature in the 65–125 ms window to the cue-consistent feature in the 175–225 ms window. Figure 1 shows the trial-averaged time courses. The single-trial time course in Figure 3 illustrates successive spike packets in both channels after the feedback-only swap. The placement of the window boundaries changes the contribution of these packets to the mean contrast.

In the coordinated-swap control, we swapped the targets of the feedback projection and the corresponding sources of the feedforward projection simultaneously, using the same decoder. In the same 344 of 384 trials, the mean H firing rate exceeded threshold and the feature opposite to the cue was decoded in all five windows. The cue-consistent feature was detected in none of the windows. This result establishes the consistency of the readout across the five windows. Determining feature identity on each return requires a measurement aligned to the phase of the spike packet, as in the proposed test in Section 7.

With RP disabled, we detected neither elevated H activity nor a feature in the late windows. With the random map, H exceeded threshold in 14.1% of trials, and the target feature was decoded in 1 of 384 trials. Temporal dispersion reduced the percentage of correct decodes by 52.1 percentage points (interval for the difference from the intact circuit, −60.7 to −43.2 percentage points). The late-cut variant was identical to the intact circuit until the intervention. In the later window, the percentage of trials with a mean H firing rate above threshold fell from 90.4% to 0.0%.

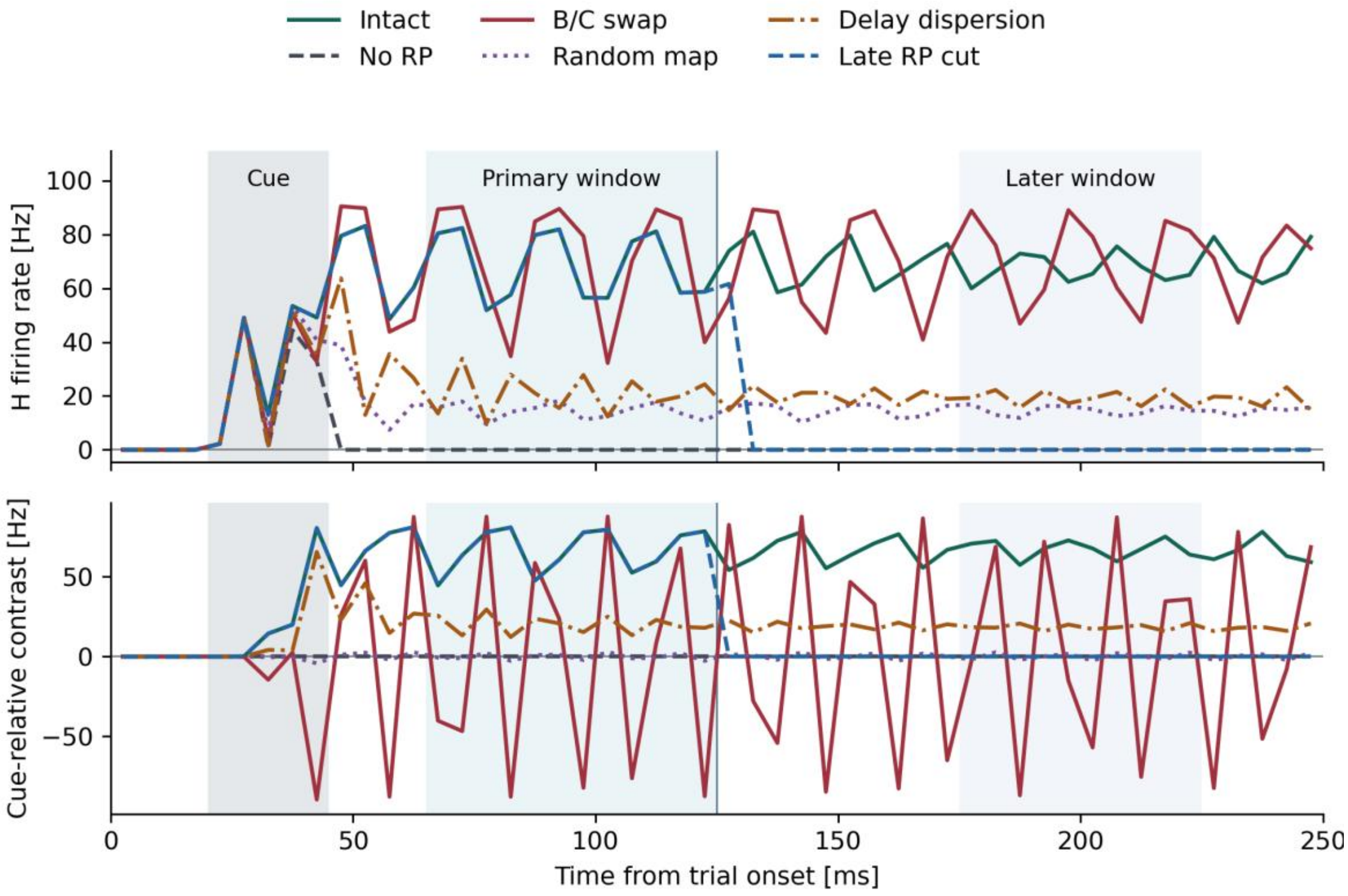

*Figure 1. Mean firing rate of the higher-level population (top) and cue-relative contrast in the lower-level map (bottom). Each point represents a 5 ms window, averaged across trials and networks. Positive contrast indicates the cue-consistent feature, and negative contrast indicates the opposite feature. The vertical line at 125 ms marks the cut in the corresponding condition only.*

**Sensitivity and numerical accuracy.** Figure 2 shows the effects of feedback delay dispersion and feedback weights. Increasing dispersion from 0 to 3 ms reduced correct reconstruction from 87.0% to 22.1% at a weight multiplier of 0.95 and from 99.7% to 68.8% at a multiplier of 1.25. Stronger feedback partly compensated for dispersion. At a multiplier of 0.65, the mean H firing rate remained below threshold at every dispersion tested. The figure maps sensitivity in a finite observation window using biologically motivated units. The gain axis reports the weight multiplier. It does not estimate $k_{\mathrm{eff}}$ from Eq. (R1). Across eight networks, reducing the time step from 0.5 to 0.25 ms preserved the percentage of correct decodes in the intact circuit (91.1%) and the absence of reconstruction with RP disabled. After swapping B and C, the opposite feature was decoded in 91.1% and 92.7% of trials at the two respective time steps. This test compares the original time step with one finer step, recalibrating the readout under the same protocol.

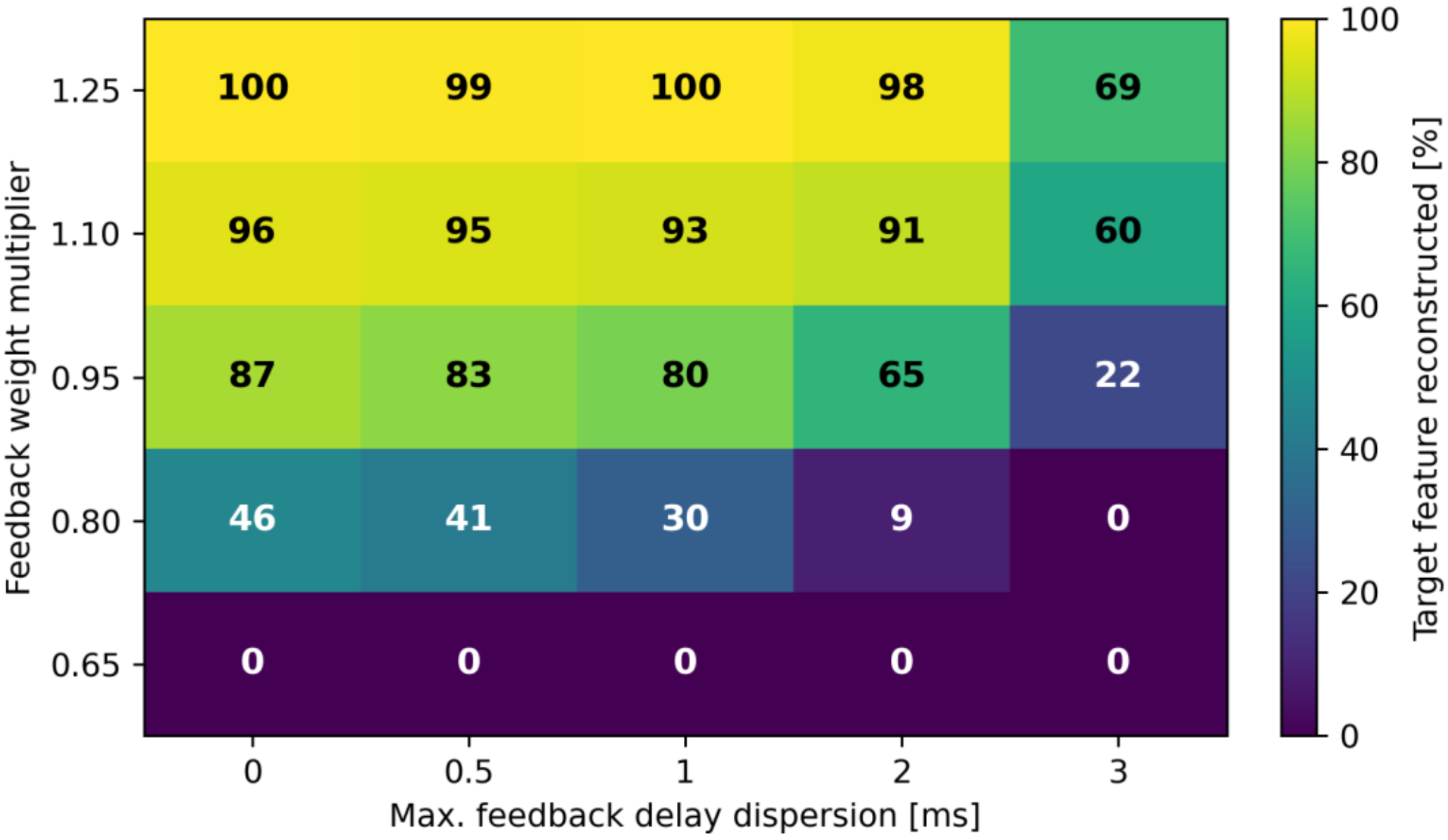

*Figure 2. Percentage of trials in which the target feature was reconstructed in the primary window as the feedback weight multiplier and the maximum dispersion of feedback delays were varied. Each cell represents 384 trials. Cell values are rounded to the nearest whole percentage point.*

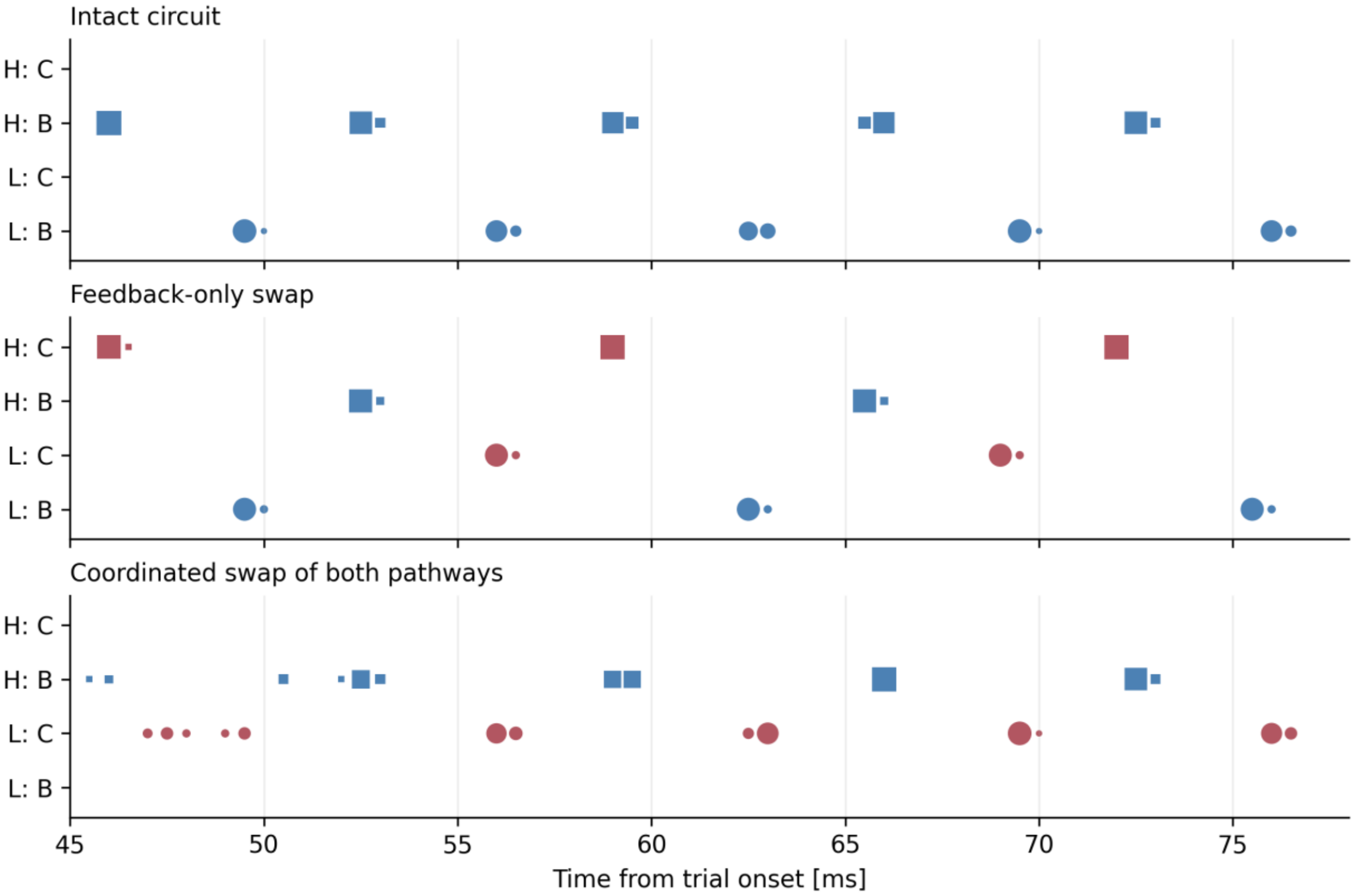

*Figure 3. A single B trial (network 1000, trial index 0) after cue offset. L and H denote the lower and higher levels. Marker area increases with the spike count in each 0.5 ms step. With the feedback-only swap, the packets engage both lower-level groups in succession. With the coordinated swap, successive strong packets in this lower-level time course occur in C.*

The model establishes the limits of these findings for the specified architecture. The training patterns are synthetic, the parameters were not fitted to a human circuit, and the background noise distribution was not characterised empirically. The range over which the findings hold in full dendritic models or in learning in a living brain remains to be determined. Applying the results to biological data requires jointly measuring coupling strength, the distribution of transmission times and the content readout.

# 6. Troxler fading and feedback adaptation

In studies of Troxler fading, changes in target visibility were accompanied by changes in microsaccadic activity (Martinez-Conde et al., 2006). Small eye movements alter the instantaneous retinal image. We hypothesise that these changes may also restore the efficacy of feedback, which gradually declines when the retinal image varies little. A separate drive term describes the direct effect of the stimulus on activation. We define a separate quantity $s_{\mathrm{ret}}(t) \geq 0$ that measures the rate of local change in the retinal image within a specified band of spatial frequencies. It is to be reconstructed from eye movements and the stimulus. For a simple scalar readout of the image, $s_{\mathrm{ret}}$ may be the magnitude of its temporal derivative. In Eq. (R24), the adaptation state decays exponentially when the image is static. Changes in the image restore loop gain more rapidly the further it is below saturation.

For quantitative measurements, we use the image and eye movements to reconstruct the dimensionless local contrast field $C(\mathbf{r}, t)$ in the retinal region $\Omega$ occupied by the stimulus after applying a prespecified spatial filter. We define $s_{\mathrm{ret}}(t)$ as the root mean square over $\Omega$ of the temporal derivative of $C$. Under this normalisation, $s_{\mathrm{ret}}$ has units of $\mathrm{s}^{-1}$, and $\zeta_{\mathrm{ad}}$ is dimensionless. We specify the frequency band, measurement region and method for smoothing the derivative before measuring the response, taking account of the spatial frequencies of the stimulus and the resolution of eye tracking.

$$\dot{g}_{\mathrm{ad}} = -\frac{g_{\mathrm{ad}}}{\tau_{\mathrm{ad}}} + \zeta_{\mathrm{ad}} s_{\mathrm{ret}}(t)(1 - g_{\mathrm{ad}}), \qquad \tau_{\mathrm{ad}} > 0, \quad \zeta_{\mathrm{ad}} \geq 0. \tag{R24}$$

Here $\tau_{\mathrm{ad}}$ is the adaptation time constant, and $\zeta_{\mathrm{ad}}$ converts image variation into a rate of feedback recovery. The product $\zeta_{\mathrm{ad}} s_{\mathrm{ret}}$ has units of inverse time. The variable $s_{\mathrm{ret}}$ describes stimulus variation. The direct effect of the stimulus on activation is represented by $I_{\mathrm{RP}}$. A static image may yield a small $s_{\mathrm{ret}}$ while maintaining a non-zero drive.

For $s_{\mathrm{ret}} = 0$, the coefficient $g_{\mathrm{ad}}$ decays exponentially. If initially $k_{\mathrm{RP}} g_{\mathrm{ad}}(0) > d_{\mathrm{RP}}$, the instantaneous gain crosses the autonomous-loop threshold at the time given by Eq. (R25).

$$t_{\times} = \tau_{\mathrm{ad}} \ln\left(\frac{k_{\mathrm{RP}} g_{\mathrm{ad}}(0)}{d_{\mathrm{RP}}}\right). \tag{R25}$$

Here $t_{\times}$ is the time at which the gain crosses the threshold **for parameter values frozen at that instant**. The time course of activation also depends on the history, the delay and any residual drive. For example, with constant $I_{\mathrm{RP}} \neq 0$ and $k_{\mathrm{eff}}$ tending to zero, the response approaches $I_{\mathrm{RP}}/d_{\mathrm{RP}}$. Predicting the reported time of fading requires an observational measure of visibility or a readout of the missing feature, together with an empirically established criterion.

For constant $s_{\mathrm{ret}} > 0$ and $\zeta_{\mathrm{ad}} > 0$, the adaptation model has the equilibrium given in Eq. (R26).

$$g_{\mathrm{ad}}^{*} = \frac{\zeta_{\mathrm{ad}} s_{\mathrm{ret}} \tau_{\mathrm{ad}}}{1 + \zeta_{\mathrm{ad}} s_{\mathrm{ret}} \tau_{\mathrm{ad}}}, \qquad k_{\mathrm{RP}} g_{\mathrm{ad}}^{*} > d_{\mathrm{RP}}. \tag{R26}$$

The second inequality gives the condition for an autonomous active state to exist at the adaptation equilibrium. Whether this state is reached depends on the activation history. For individual microsaccades, input variation changes over time, and Eq. (R24) must be integrated with the observed time course. The constant term in this example represents an idealised condition.

**Numerical examples.** For $d_{\mathrm{RP}} = 2\,\mathrm{s}^{-1}$, $k_{\mathrm{RP}} = 3\,\mathrm{s}^{-1}$, $\tau_{\mathrm{ad}} = 2\,\mathrm{s}$ and $g_{\mathrm{ad}}(0) = 1$, Eq. (R25) gives $t_{\times} = 2\ln(3/2)\,\mathrm{s} \approx 0{,}81\,\mathrm{s}$. With $\zeta_{\mathrm{ad}} s_{\mathrm{ret}} = 0{,}5\,\mathrm{s}^{-1}$, we obtain $g_{\mathrm{ad}}^{*} = 0{,}5$ and $k_{\mathrm{eff}}^{*} = 1{,}5\,\mathrm{s}^{-1}$. Feedback remains positive and below threshold. With $\zeta_{\mathrm{ad}} s_{\mathrm{ret}} = 1{,}5\,\mathrm{s}^{-1}$, we obtain $g_{\mathrm{ad}}^{*} = 0{,}75$, $k_{\mathrm{eff}}^{*} = 2{,}25\,\mathrm{s}^{-1}$ and the positive equilibrium $x_{\mathrm{RP}}^{*} = 0{,}125\,x_{\mathrm{sat}}$ for the autonomous loop. In the latter case the equilibrium gain exceeds the threshold. These parameter values are illustrative and do not represent estimates from human data.

Controlled stimulus translations allow us to test whether the loop preserves feature content when its retinal location changes. If the neural response translates with the stimulus, the translation can be reversed before the readouts are compared. Under exact translation equivariance, all aligned readouts are identical, so their average has the same form even for a finite set of measurements. Changes in the field of view, image cropping or registration errors can break this equivalence. In such cases, tests using stimulus translations should measure content preservation and changes in visibility separately. In MEM notation, content preservation can be measured after aligning the patterns $\hat{h}_{sens}(t)$ in a common map coordinate system.

## 6.1. Distinguishing the sources of adaptation

We use the same retinal input and visibility criterion for all comparisons. Let $I_0(t)$ denote the unadapted drive derived from the stimulus and eye movements. The variable $g_{\mathrm{ad}}(t)$ is determined by Eq. (R24). The hypotheses differ in where adaptation acts. Table 3 compares variants with a shared adaptation state. Section 6.2 allows the two pathways to have different adaptation states and baselines.

*Table 3. Three hypotheses about where adaptation acts in the scalar model.*

| Hypothesis | Effective drive | Loop gain |
| --- | --- | --- |
| Input adaptation | $I_0(t)g_{\mathrm{ad}}(t)$ | $k_{\mathrm{RP}}$ |
| Feedback adaptation | $I_0(t)$ | $k_{\mathrm{RP}}g_{\mathrm{ad}}(t)$ |
| Adaptation of both pathways | $I_0(t)g_{\mathrm{ad}}(t)$ | $k_{\mathrm{RP}}g_{\mathrm{ad}}(t)$ |

Fitting a single visibility decay curve generally cannot distinguish these mechanisms. We calibrate an early contrast-dependent readout and the late feature readout from Section 4.1 on independent trials. We then compare predictions in held-out combinations of contrast and controlled stimulus translations, and, where neural recordings are available, under selective attenuation of feedback. Loss of the early readout, as predicted by input adaptation, and selective loss of late reconstruction with a preserved early readout provide distinct signatures of these hypotheses. Equation (R25) predicts when the dynamical threshold is crossed. The time of reported visibility loss is determined by a separate observational measure.

## 6.2. Separate adaptation states and non-zero gain during fixation

A static image may leave feedforward and feedback transmission effective. To allow for different adaptation dynamics, we introduce two states $g_j$, where $j \in \{\mathrm{ff}, \mathrm{fb}\}$ identifies the feedforward or feedback pathway. The parameter $g_{j,\mathrm{min}}$ is the limiting level when the image does not change, $\tau_j$ is the adaptation time constant in seconds, and $\zeta_j$ determines the sensitivity of the pathway to image variation. The product $\zeta_j s_{\mathrm{ret}}$ has units of inverse time.

$$\dot{g}_j(t) = -\frac{g_j(t)-g_{j,\mathrm{min}}}{\tau_j} + \zeta_j s_{\mathrm{ret}}(t)\left[1 - g_j(t)\right], \qquad g_{j,\mathrm{min}} \le g_j(t) \le 1. \tag{R27}$$

We assume $0 \le g_{j,\mathrm{min}} \le 1$, $\tau_j > 0$ and $\zeta_j \ge 0$. The interval is invariant when $s_{\mathrm{ret}} \ge 0$. In the scalar model, the drive-adaptation hypothesis modulates $I_{\mathrm{RP}}$ through $g_{\mathrm{ff}}$, and the recurrence-adaptation hypothesis modulates the gain according to $k_{\mathrm{eff}} = k_{\mathrm{RP}}g_{\mathrm{fb}}$. In the two-level circuit, the reduction corresponds to the special case in which the external component of the input changes and the feedforward gain within the loop stays fixed. If adaptation also affects this internal transmission, we must allow $b_{\mathrm{ff}}(t)$ to vary independently and track the product in Eq. (R10).

When the image is static, the instantaneous loop gain can cross the threshold only if $g_{\mathrm{fb,min}} < d_{\mathrm{RP}}/k_{\mathrm{RP}} < g_{\mathrm{fb}}(0)$ and $k_{\mathrm{RP}} > 0$. Then

$$t_{\times} = \tau_{\mathrm{fb,ad}} \ln\left(\frac{g_{\mathrm{fb}}(0)-g_{\mathrm{fb,min}}}{d_{\mathrm{RP}}/k_{\mathrm{RP}}-g_{\mathrm{fb,min}}}\right). \tag{R28}$$

Here $\tau_{\mathrm{fb,ad}}$ is the value of $\tau_j$ for feedback adaptation and is distinct from the transmission delay in Eq. (R8a). When the lower bound is zero, this reduces to Eq. (R25). A single visibility decay curve cannot determine how adaptation is distributed between pathways. Fitting the model requires separate readouts shortly after an eye movement and in the late reconstruction window, with the stimulus and motion of the retinal image controlled. The simulation in Section 5 concerns reverberation after a brief cue and does not include psychophysical calibration of Troxler fading.

## 7. Experimental tests in biological circuits

**Testing whether feedback is necessary.** Responses should be recorded simultaneously in the lower-level map and the higher-level population. After presenting a cue, compare trials with intact RP, selectively attenuated RP and a sham intervention. The intervention can also be applied once the late response has stabilised, as in the control in Section 5.2. Before interpreting the result, establish that the intervention weakened transmission in the intended direction and preserved the early feedforward response. If the feature readout persists after effective attenuation of feedback with the drive matched, that would weigh against the necessity of the pathway in the circuit studied.

**Testing content specificity.** Two cues predict different features that are physically absent. Decoder calibration on direct feature presentations should be completed before the occlusion trials. Prespecify the time windows, establish the baseline and detection threshold, and compare the contrast $D_{BC}$ at comparable aggregate H activity. Selective reconstruction predicts that changing the cue will reverse the sign of the contrast. The data should also distinguish loss of the feature from a switch to an alternative pattern. Using the same fixed readout to decode receptor-evoked and reconstructed activity tests whether the representations correspond.

Distinguishing initial reconstruction from subsequent dynamics requires readouts in short windows aligned to the first feedback response. Measurements of pattern identity on individual traversals of the loop, the number of switches and the duration of persistence would address this distinction. To assess preservation of the full map configuration, supplement the B/C contrast with a measure of similarity to an independent sensory pattern. In a task with two learned associations, the same cue can predict different features depending on context. Selectively attenuating one existing pathway would test whether a change in the readout follows a change in feedback while the early response is preserved. This provides a biologically interpretable test of selective transmission when the physical permutation of targets used in simulation is impracticable.

**Threshold, synchrony and parameters.** Weak directional perturbations and free decay after attenuation of feedback can be used to estimate $d_{\mathrm{lo}}$, $d_{\mathrm{hi}}$ and the effective gains $b_{\mathrm{ff}}$ and $b_{\mathrm{fb}}$ at the same operating point. With sufficiently precise measurements, the filter predictions from Eq. (R15) can be compared with the scalar-loop approximation. A separate test should vary the amplitude and temporal dispersion of a finite spike packet while keeping total input strength as constant as possible. It should also assess how transmission depends on the refractory phase of the target cells. Single-cell measurements could include the potential before firing, the membrane time constant under weak drive and the timing of responses to an identified input. Effective gains of population readouts aggregate contributions across synapses.

**Testing adaptation and behavioural relevance.** In the Troxler paradigm, compare adaptation of the input, the feedback pathway and both pathways on held-out combinations of stimulus contrast and translation. Late reconstruction with the early response preserved and retinal stimulation controlled can reveal the contribution of feedback. A separate study should compare the reconstructed feature with a report of experience or an action that requires the corresponding information. Testing the broader MEM hypothesis of phenomenal experience also requires measuring interoceptive state. The trace hypothesis in Section 3 can be tested by presenting the identical cue again after a delay, with exposure strength matched and measured loop activation duration varied.

## 8. Conclusions

The layered MEM equations provide a basis for defining separate readouts of activity and content. In a single-channel positive feedback loop, the threshold is set by the balance between gain and decay. Eliminating the lower-level population retains its response as a filter. With inhibition or competition, the signs of the couplings, the delays and the direction of measurement must be taken into account. Small-signal stability and initiation by a finite spike packet require different experiments. Relating them quantitatively would require estimating the spiking model's response to weak perturbations at the same operating point.

In the simulation, similar proportions of trials with above-threshold mean H activity coincided with different feature readouts. After a feedback-only swap, the sign of the contrast depended on the window, and individual trials illustrate possible alternation between channels. After a coordinated swap in both pathways, the opposite feature and elevated H activity were detected in the same 344 trials across all five windows. The findings show that content selection depends on transmission through the entire loop at the given network state. Whether feature identity is maintained or changes on individual returns of a packet is a separate, testable prediction. Cutting feedback eliminated the detectable late response, and dispersion of feedback delays reduced correct feature decoding.

We have developed a biologically motivated, testable model of a local reconstruction mechanism in MEM. The comparison with the G&V manuscript concerns local stability criteria and content measures in different tasks. The link between the reconstructed pattern and conscious experience belongs to the broader MEM hypothesis and requires independent measurements of interoception, perception and behaviour. Modelling richer mental life requires further work on interactions among multiple levels, modalities and regulatory circuits.

### Declarations:

**Data and code availability.** The supplementary package accompanying the manuscript provides the code, synthetic data, trial-level results and instructions for reproducing the analyses. Appendix A describes its contents.

**Ethics approval and participant consent.** This study consists exclusively of simulations using synthetic data. It involved no human participants or animals.

This work did not benefit from any form of funding.

Both authors contributed equally to this article.

## Appendix A. Reproduction of the results

The reproducibility package contains the code, trial-level results, aggregated results and plotting script. The main simulation uses Python 3.12 and NumPy 2.3.5. We combine the master seed 20261206 with the network and stage identifiers. Separate random streams generate training data, calibration data, held-out sensory trials and test trials. All conditions for a given network use identical input arrays. The code checks the behaviour of the delay scheduler and preservation of weights in the control variants. The script symulacja.py reproduces the main series, the gain and transmission timing sweep, and the time-step comparison. The script analiza_okien.py reproduces the results in Section 5.3 for shifted windows and the coordinated swap. The script rysunki.py generates all three figures from the results of both analyses. Commands and column definitions are provided in README.md.

The sensitivity analysis for window placement retained the original calibration, sequences and seeds from Section 5.2. Only the start and end of the readout window were varied. The coordinated control used the B/C swap with an additional permutation of the source columns of the feedforward block and of the corresponding delay columns. For each network, the first 20 columns of this block were swapped with the last 20, preserving their order within each group. In both tests, the remaining blocks, inputs, readout thresholds and decoder feature assignments followed Section 5.2. The coordinated control was evaluated in the 60–120, 65–125, 70–130, 75–135 and 175–225 ms windows.

The additional analysis reports readouts for each window, identifiers of trials meeting the joint criterion across all five windows, and spike-count time series in 0.5 ms steps for the four excitatory groups. Figure 3 shows the first test trial in network 1000, selected by its index.

**Use of generative tools.** ChatGPT assisted with writing and checking the simulation code and with the English translation. The authors are responsible for the conception of the study, analysis of the results, interpretation of the methods and findings, and editing of the manuscript.

**Link to the MEM reproducibility package:**
**https://www.dropbox.com/scl/fi/z5kc5ttq8nm3816w0sgcs/ESM_1.zip?rlkey=rzeghub74qczdv5grtzc4t3bf&st=anxzim1a&dl=0**